\documentclass[
superscriptaddress,
reprint,
preprintnumbers,
 amsmath,amssymb,
 aps,
 prd,
twocolumn,
]{revtex4-2}

\usepackage{xcolor}
\usepackage{graphicx}
\usepackage{dcolumn}
\usepackage{bm}
\usepackage{hyperref}
\usepackage{mathtools}
\usepackage{ulem}
\usepackage{setup}

\renewcommand{\d}{{\rm d}}

\def\lapprox{\lower .7ex\hbox{$\;\stackrel{\textstyle <}{\sim}\;$}}
\def\gapprox{\lower .7ex\hbox{$\;\stackrel{\textstyle >}{\sim}\;$}}
\definecolor{lightgray}{HTML}{A6A39A}
\definecolor{darkgray}{HTML}{504E48}
\definecolor{silver}{HTML}{E0DFDE}
\definecolor{brown}{HTML}{5F4541}
\definecolor{beige}{HTML}{DCCCAC}
\definecolor{green}{HTML}{31AA40}
\definecolor{yellow}{HTML}{F6B65A}
\definecolor{blue}{HTML}{568BCF}
\definecolor{red}{HTML}{AE1932}
\definecolor{orange}{HTML}{D16F15}

\newcommand{\ycut}{y_{\text{cut}}}

\newcommand{\Hbb}{H \to b\bar b}
\newcommand{\Hcc}{H \to c\bar c}
\newcommand{\Hgg}{H \to gg}
\newcommand{\SKMB}{\texttt{SMKKS19\_B}\xspace}
\newcommand{\SKMD}{\texttt{SMSKA19\_D}\xspace}
\newcommand{\CNOB}{\texttt{BCS23\_B}\xspace}
\newcommand{\CNOD}{\texttt{BCS23\_D}\xspace}
\newcommand{\HAPS}{\texttt{HAPS\_H}\xspace}
\newcommand{\xh}{x_\text{\it \scriptsize H}}

\begin{document}

\preprint{CERN-TH-2026-352, ZU-TH 63/26}%

\title{Heavy-Hadron Fragmentation in Higgs Decays at NNLO in QCD at Lepton Colliders}

\author{Simone Caletti}
    \email{simone.caletti@unito.it}
    \affiliation{Dipartimento di Fisica, Università di Torino, and INFN, Sezione di Torino, Via Pietro Giuria 1, I-10125, Torino, Italy}
\author{Aude~Gehrmann--De Ridder}
    \email{gehra@phys.ethz.ch}
    \affiliation{Institute for Theoretical Physics, ETH, 8093 Z{\"u}rich, Switzerland}
    \affiliation{Physik-Institut, Universit{\"a}t Z{\"u}rich, 8057 Z{\"u}rich, Switzerland}
\author{Matteo~Marcoli}
    \email{matteo.marcoli@cern.ch}
    \affiliation{Theoretical Physics Department, CERN, 1211 Geneva 23, Switzerland}
\author{Francesco~Merlotti}
    \email{fmerlotti@phys.ethz.ch}
    \affiliation{Institute for Theoretical Physics, ETH, 8093 Z{\"u}rich, Switzerland}

\begin{abstract}
We present next-to-next-to-leading order predictions in QCD for semi-inclusive and in-jet hadron production in the hadronic decays of a Higgs boson in the $e^+e^-\to ZH$ reaction.
We investigate the contribution of different Higgs decay modes, to charm and bottom quarks via Yukawa interaction and to gluons via an effective vertex, to the production of $B$- or $D$-mesons.
Differential predictions in the hadron energy fraction can enhance the sensitivity to specific decay modes, especially in exclusive setups where the hadron is required to be found in a jet.
These results indicate promising avenues for both the extraction of Yukawa couplings and the determination of heavy-hadron fragmentation functions at future Higgs factories.

\end{abstract}

\maketitle
\flushbottom

\section{Introduction}
\label{sec:intro}
Precision measurements of the Higgs-boson couplings are among the central goals of future electron--positron colliders such as FCC-ee~\cite{FCC:2018byv, FCC:2025lpp}, CEPC~\cite{CEPCStudyGroup:2018ghi} and ILC~\cite{ILC:2013jhg}.
The cross section for the Higgsstrahlung process $e^+e^-\to ZH$ reaches its maximum around \mbox{$\sqrt{s}=240$~GeV}, where this mechanism represents the dominant Higgs production mode. This has motivated the choice of $\sqrt{s}=240$~GeV for the Higgs-factory stage of the FCC-ee programme~\cite{FCC:2025lpp}.
When the $Z$ boson decays leptonically, the Higgs boson can be precisely reconstructed from the recoil against the lepton pair, independently of its decay products.
This makes the process an ideal laboratory for the hadronic decays of the Higgs boson, $\Hbb$, $\Hcc$ and $\Hgg$, which together account for about 70\% of all Higgs decays, and hence for constraining the bottom and charm Yukawa couplings and the effective Higgs--gluon coupling.

In Ref.~\cite{Caletti:2025pot}, jet observables and jet rates in \mbox{$e^+e^-\to ZH$} were computed at next-to-next-to-leading order (NNLO) in QCD. Beyond jet observables, final states containing identified hadrons carry direct information on the flavour of the parton that initiated them.
Heavy-flavour hadrons are the key ingredient in $b$- and $c$-tagging, and are therefore central to separating the decay modes $\Hbb$, $\Hcc$, and $\Hgg$~\cite{Bedeschi:2022rnj, Knobbe:2023njd, Ma:2024qoa}, with the aim of extracting precise measurements of the Yukawa couplings.
Their theoretical description requires parton-to-hadron fragmentation functions (FFs), which encode the non-perturbative transition from partons to hadrons and are determined from data in global fits~\cite{Cacciari:2005uk, Bonino:2023icn, Soleymaninia:2017xhc, Salajegheh:2019ach, Salajegheh:2019nea, Soleymaninia:2026xjq, Czakon:2022pyz}.
Precise predictions for identified-hadron observables are thus needed not only to investigate the hadronic decays of a Higgs boson, but also to improve the understanding of hadronisation itself.

Electron--positron annihilation provides the cleanest environment to study fragmentation.
Single-inclusive hadron production in $e^+e^-$ annihilation (SIA) is known at NNLO~\cite{Rijken_1996, Mitov_2006}, and was recently pushed to next-to-next-to-next-to-leading order (N$^3$LO)~\cite{He_2025}.
Di-hadron production in lepton collisions has also been recently computed at NNLO~\cite{Chen:2026skf, bruschke2026dihadronpairinvariantmassdistributions}.
Fully differential NNLO predictions for more exclusive observables, such as hadron-in-jet production in two- and three-jet events~\cite{Bonino:2026dvr}, have also become available.
Hadronic Higgs decays at future Higgs factories, with large samples of tagged $ZH$ events, will provide complementary information to determine the less well-known components of the heavy-quark and gluon FFs.

In this Letter, we extend the calculation of Ref.~\cite{Caletti:2025pot} to identified-hadron production by including parton-to-hadron fragmentation in the description of the Higgs decay.
We present NNLO QCD predictions for two classes of observables in $e^+e^-\to ZH$ with $Z\to\ell^+\ell^-$: the semi-inclusive production of identified hadrons and the production of identified hadrons inside the leading jet in two-jet exclusive events.
We focus on $B$-mesons and $D$-mesons, study the perturbative convergence and the dependence on the FF set, and assess to what extent hadronic observables can enhance the separation of the individual Higgs decay channels, with a view to extracting the bottom and charm Yukawa couplings.
For the remainder of the paper, we refer to the $B$ or $D$-meson fragmentation set as the the sum of the individual positively and negatively charged meson fragmentation functions.

\section{Methodology}
\label{sec:methodology}

In this section, we present the framework of our theoretical calculation.
Both the $Z$ and Higgs bosons are treated off-shell, with the $Z$ boson decaying leptonically, i.e., $Z \to \ell^+ \ell^-$, and the Higgs boson $H$ decaying hadronically either to quarks via Yukawa interaction or to gluons via an effective interaction derived in the heavy-top-quark mass limit~\cite{Wilczek:1977zn,Shifman:1978zn,Inami:1982xt}.
In the former, we include the decay to bottom and charm quarks, $\Hbb$ and $\Hcc$, and consider the quarks as massless with a non-vanishing Yukawa coupling.
In the assumption of kinematically massless quarks, the three decay modes do not interfere, allowing us to calculate their higher-order QCD corrections independently.

The fully differential cross section for identified hadron production at electron--positron colliders reads
\begin{align}
  \d \sigma^h = \sum_p \d \sigma_p^h = \sum_p \int \d z\, D_p^h(z,\mu_a^2) \,\d \hat{\sigma}_p(z,\mu_a^2) \,,
\end{align}
where the fragmentation function $D_p^h$ describes the transition of the parton $p$ to the identified hadron $h$.
Collinear factorisation is performed at the fragmentation scale $\mu_a$.
The one-parton-exclusive cross section $\d \hat \sigma_p$ is expressed in the factorised form
\begin{align}
  \d\hat{\sigma}_p = \int \text{d} q^2 \, \d\sigma_{ZH} \times \frac{1}{(q^2-m_H^2)^2 + \Gamma_H^2m_H^2} \times \d \hat{\Gamma}_{H\to p} \,,
\end{align}
where $\d\sigma_{ZH}$ includes the electroweak $Z$ and Higgs bosons production and the leptonic decay of the $Z$ boson.
The Higgs boson mass and width are respectively denoted as $m_H$ and $\Gamma_H$.
The one-parton-identified Higgs decay width $\d \hat{\Gamma}_{H\to p}$ admits a perturbative expansion in the renormalised strong coupling constant $\alpha_s(\mu_r^2)$
\begin{align}
  \d \hat{\Gamma}_{H\to p} = \sum_{k=0}\left(\frac{\alpha_s\left(\mu_r^2\right)}{2\pi}\right)^{k} \d \hat{\Gamma}_{H\to p}^{(k)}\left(\mu_r^2,\mu_a^2\right),
\end{align}
where $\mu_r$ is the renormalisation scale. The LO inclusive Higgs decay widths read
\begin{align}
	\Gamma^{(0)}_{H\to q\bar{q}} & = \frac{y_q^2(\mu_r^2)m_H\NC}{8\pi} \,, \nonumber \\
    \Gamma_{H\to gg}^{(0)} & = \frac{\lambda_0^2(\mu_r^2)m_H^3(\NC^2-1)}{64\pi} \, ,
	\label{eq:ratesLO}
\end{align}
with
\begin{align}
	y_q^2(\mu_r^2) = m_q^2(\mu_r^2)\sqrt{2}\GF\,, \quad \lambda_0^2(\mu_r^2) = \frac{\alpha_s^2(\mu_r^2)\sqrt{2}\GF}{9\pi^2}\,,
  \label{eq:couplings}
\end{align}
where $\GF$ is the Fermi constant.
We renormalise both quantities above in the $\overline{\text{MS}}$ scheme.
The running of the Yukawa coupling and of the top-quark mass, which enters the higher-order corrections of the $Hgg$ Wilson coefficient, is performed according to \cite{Vermaseren:1997fq}.

To compute higher-order corrections, we rely on the antenna subtraction method~\cite{Gehrmann-DeRidder:2005btv,Currie:2013vh} within the \NNLOJET parton-level Monte Carlo event generator~\cite{NNLOJET:2025rno}.
We follow the implementation of the $e^+e^-\to ZH$ process described in detail in~\cite{Caletti:2025pot}, and rely on the recent extensions of the antenna subtraction formalism to account for identified hadrons in the final state~\cite{Gehrmann:2022pzd,Gehrmann:2022cih,Bonino:2024adk}.
This extended formalism was recently employed to compute identified hadron production in association with an electroweak vector boson at the LHC up to NNLO~\cite{Caletti:2024xaw, Fiore:2026pot, Fiore:2026afp}, and hadron-in-jet observables at LEP up to NNLO~\cite{Bonino:2026dvr}.
The infrared structure of the identified hadron production in the decay channel $H\to q\bar q$ resembles that of the identified hadron production in $e^+e^- \to 2$ jets, implemented and validated in~\cite{Bonino:2026dvr}.
Instead, the subtraction for identified hadron production in the $H \to gg$ channel represents a novelty in the antenna subtraction formalism.
Its implementation has been checked using the NNLO coefficient functions~\cite{Soar:2009yh,Almasy:2011eq}.

We consider $e^+e^-\to ZH$ at $\sqrt{s}=240~\GeV$, with the $Z$ boson decaying in a single charged lepton channel.
Electroweak parameters are fixed in the $G_\mu$ scheme, with $\GF=1.1664\times10^{-5}~\GeV^{-2}$, $m_Z=91.188~\GeV$, $\Gamma_Z=2.4952~\GeV$, $m_H=125.09~\GeV$and $\Gamma_H=4\times10^{-3}~\GeV$.
The bottom and charm quarks couple to the Higgs boson through the $\overline{\rm MS}$ Yukawa couplings evaluated at the Higgs mass, $y_b(m_H)=0.011309$ and $y_c(m_H)=0.0024629$.
For the gluonic decay mode, the effective coupling $\lambda_0^2(\mu^{2}_r)$ of Eq.~\eqref{eq:couplings} is rescaled to account for finite top-, \mbox{bottom-,} and charm-mass effects~\cite{Spira:1997dg} and for electroweak corrections~\cite{Actis:2008ug}, using the $\overline{\rm MS}$ top-quark mass $m_t(m_H)=166.48$~GeV.
The strong coupling is taken as $\alpha_s(m_Z)=0.118$ and evolved with LHAPDF6~\cite{Buckley:2014ana}.

The renormalisation and fragmentation scales are set to $\mu_r=\mu_a=m_H$.
Theoretical uncertainties are estimated by varying the two scales independently by a factor of two around this central value, under the constraint $1/2\leq \mu_r/\mu_a\leq 2$, as customary in the 7-point scale variation prescription.

We present predictions for two phenomenological setups.
Firstly, we consider semi-inclusive hadron production with distributions differential in
\begin{equation}
    \xh = \frac{E_h}{m_H}\,,
\end{equation}
where $E_h$ is the energy of the hadron in the laboratory frame, and with $\xh \in [0.15,0.65]$.
Secondly, we study hadron-in-jet production in a two-jet exclusive setup.
Jets are reconstructed employing the Durham clustering algorithm~\cite{Catani:1991hj} with parameter $\ycut = 0.01$, and ordered in energy.
We then require the leading and sub-leading jets to have $E_{j_1} \geq 75~\GeV$ and $E_{j_2} \geq 50~\GeV$.
This prevents the appearance of Sudakov shoulders in the kinematical distributions, as shown in~\cite{Caletti:2025pot}.
We further demand the hadron to be found in the leading jet, and present differential distributions in the in-jet variable
\begin{equation}
    x_j = \frac{E_h}{E_{j_1}}\,,
\end{equation}
with $x_j \in [0.45,0.95]$ for $B$-meson production and \mbox{$x_j \in [0.35,0.85]$} for $D$-meson production.
The variable $x_j$ matches the FF convolution variable $z$ in the LO kinematics, allowing us to access directly the shape of the FF and its higher-order corrections.

\section{On the Perturbative Convergence}
\label{sec:perturbative}

In this section we discuss the perturbative convergence of our results.

\begin{figure}[ht!]
  \centering
  \includegraphics[width=\linewidth]{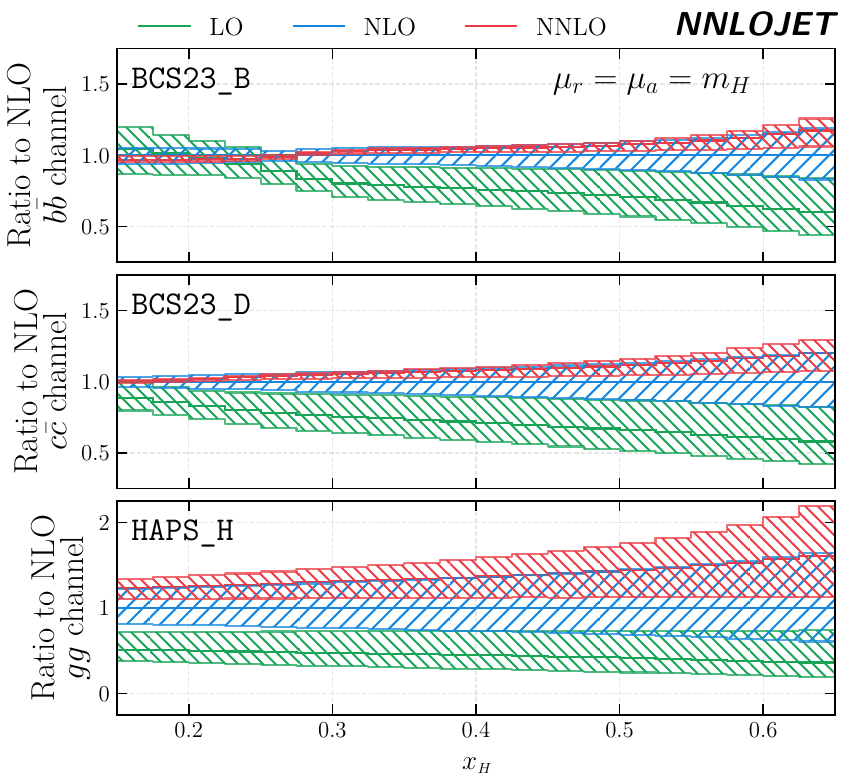}
  \caption{LO (green), NLO (blue) and NNLO (red) predictions normalised to the NLO results for the differential distribution in $\xh$.
  All FF sets are at NNLO level. Bands indicate the 7-point scale variation envelope.
  Top: predictions for the $\Hbb$ channel are produced with the $B$-meson \CNOB set \cite{Bonino:2023icn}.
  Centre: predictions for the $\Hcc$ channel are produced with the $D$-meson \CNOD set \cite{Bonino:2023icn}.
  Bottom: predictions for the $\Hgg$ channel are produced with the charged hadron \HAPS set \cite{Soleymaninia:2026xjq}.}
  \label{fig:perturbative-convergence-incl}
\end{figure}
\begin{figure}[ht!]
  \centering
  \includegraphics[width=\linewidth]{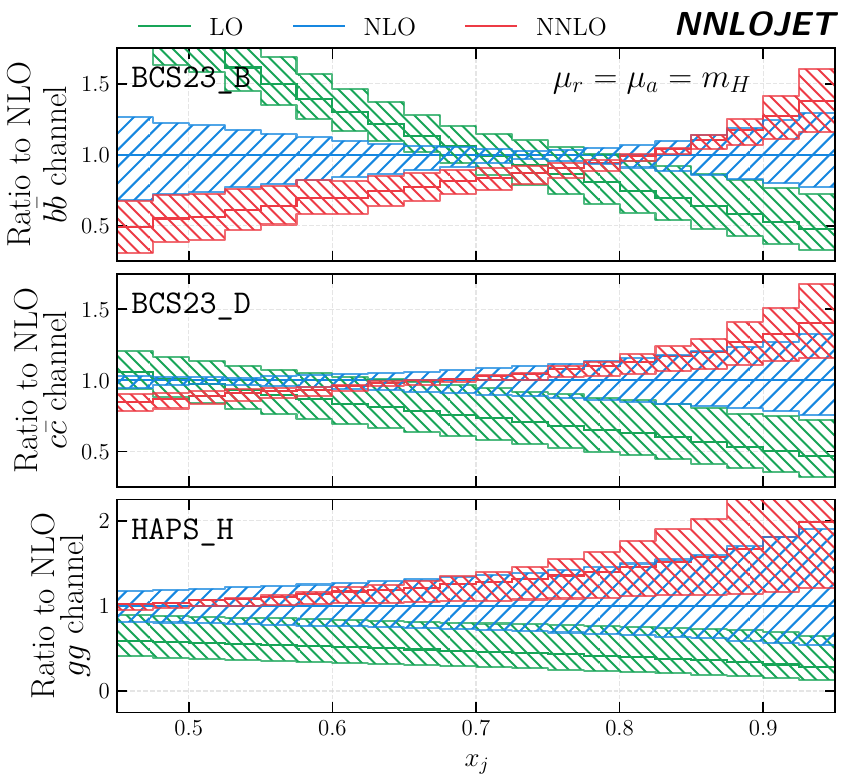}
  \caption{Same panel composition as Fig.~\ref{fig:perturbative-convergence-incl} in the two-jet exclusive setup, with $y_{\rm cut}=0.01$ in the Durham algorithm. Distributions are presented differential in $x_j$.}
  \label{fig:perturbative-convergence-excl}
\end{figure}
Predictions for hadronic observables rely on non-perturbative FFs and can exhibit a strong dependence on the choice of FF set, particularly in channels dominated by partons whose FFs are poorly constrained, leading to noisy and unstable results.
Therefore, for each decay channel we select a FF set with well-determined parton-to-hadron FF for the leading contribution.
We employ the charged $B$-meson \CNOB and the charged $D$-meson \CNOD NNLO FF sets~\cite{Bonino:2023icn} respectively for the $\Hbb$ and $\Hcc$ channels, and the charged light hadron \HAPS NNLO FF set~\cite{Soleymaninia:2026xjq} for the $\Hgg$ channel.
The \CNOB and \CNOD are perturbative FF sets~\cite{Mele:1990cw} with a non-perturbative Kartvelishvili function~\cite{Kartvelishvili:1977pi} with parameter $\alpha = 25$ and $\alpha = 30$ respectively.

In Fig.~\ref{fig:perturbative-convergence-incl} we display the predictions for the semi-inclusive hadron production cross section differential in $\xh$ for the three selected decay channels.
The distributions are normalised to the central NLO results.
In the $\Hbb$ and $\Hcc$ channels we observe a substantial positive correction to the LO when the NLO contributions are included.
NNLO corrections are smaller throughout the whole $\xh$ spectrum, reaching up to $\approx15$\% in the right tail of the distribution.
At this order, we observe good perturbative convergence, with the central value of the NNLO calculation lying within or at the boundary of the NLO uncertainty bands.
Regarding the $\Hgg$ channel, we observe larger scale variation uncertainties beyond LO.
Similarly to what happens in the Yukawa channels, the NLO calculation gives sizeable corrections, yielding approximately a factor of two with respect to the LO.
For this channel, the NNLO predictions produced with central scales sit almost exactly at the upper limit of the NLO uncertainties, representing a sizeable correction to the NLO result, up to 
$\approx50$\% in the large-$\xh$ region.

In Fig.~\ref{fig:perturbative-convergence-excl} we present the predictions through NNLO for the hadron-in-jet production cross section differential in $x_j$. 
The predictions are presented normalised to the NLO distribution in the chosen range for $B$-meson production, $x_j \in [0.45,0.95]$, and the employed FF sets are the same as in Fig.~\ref{fig:perturbative-convergence-incl}.
In general, predictions are characterised by larger NLO and NNLO corrections and uncertainty bands, which is expected given the more exclusive setup.
In both the $\Hbb$ and $\Hcc$ channels, the higher-order corrections are negative on the left-hand side of the selected range and turn positive as $x_j$ increases.
In contrast to the inclusive case, the scale variation uncertainties at NLO are unable to predict the size of the next perturbative order.
In the $\Hbb$ case, NNLO corrections approximately range between $-50$\% at small $x_j$ and $+35\%$ at large $x_j$ with respect to the NLO results.
The predictions for the $\Hcc$ channel behave similarly, with milder negative corrections in the small-$x_j$ region.
Finally, for the $\Hgg$ channel, we find very small corrections at low $x_j$, which grow to $\approx100$\% with respect to the NLO curve as $x_j$ increases, with a particularly large theoretical uncertainty band.

\section{\texorpdfstring{$B$}{B}-Meson Results}
\label{sec:b-results}

\begin{figure}[ht!]
  \centering
  \includegraphics[width=\linewidth]{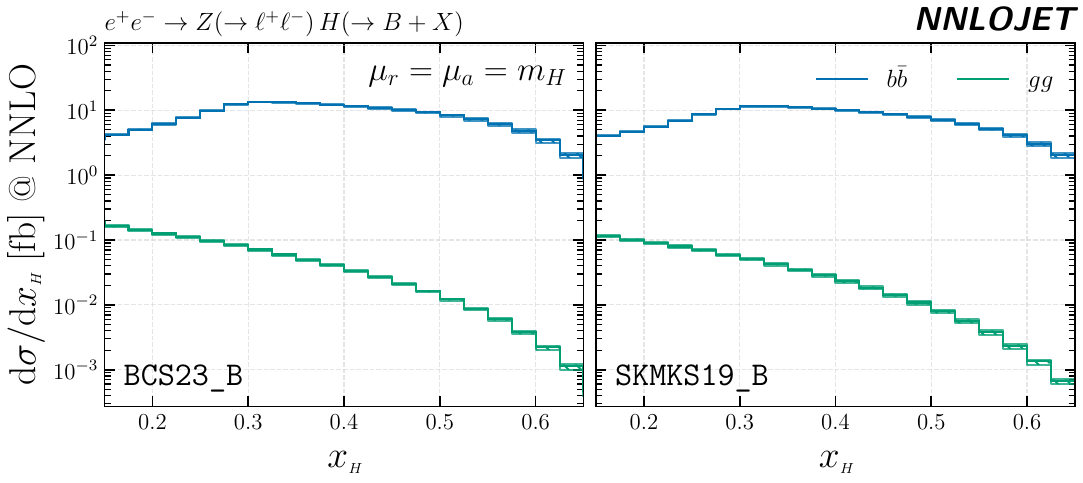}
  \includegraphics[width=\linewidth]{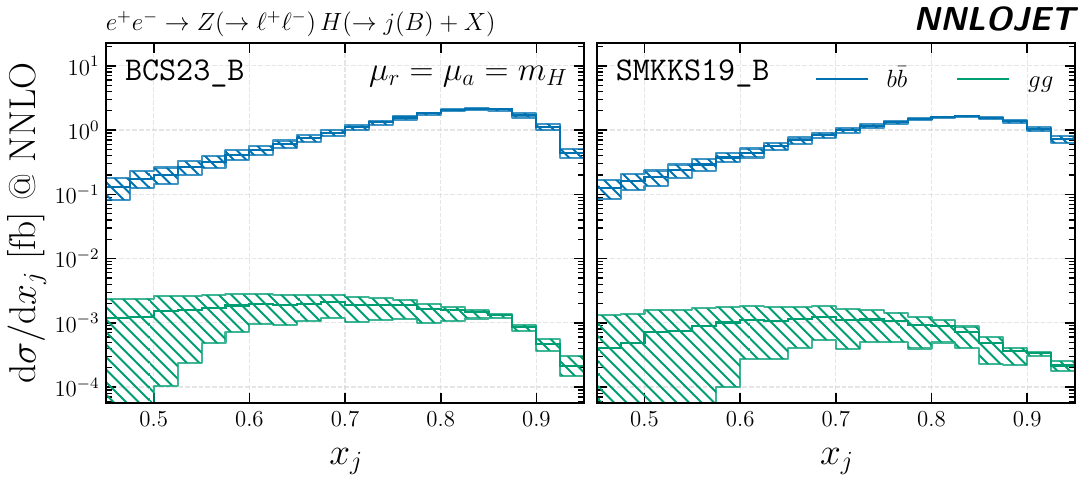}
  \caption{Predictions of the cross section distribution for semi-inclusive (top) and in-jet (bottom) $B$-meson production respectively differential in $\xh$ and $x_j$ for $\Hbb$ (blue) and $\Hgg$ (green) channels at NNLO produced with the \CNOB (left) and the \SKMB (right) FF sets. Bands indicate the 7-point scale variation envelope.}
  \label{fig:b-had}
\end{figure}
In Fig.~\ref{fig:b-had} we present predictions through NNLO for the semi-inclusive (top) and the in-jet (bottom) $B$-meson production cross section differential in $\xh$ and $x_j$, respectively.
We consider the aforementioned \CNOB~\cite{Bonino:2023icn} (left) and the \SKMB~\cite{Salajegheh:2019ach} (right) NNLO FF sets.
Due to a two-fold suppression by the Yukawa coupling and the $c$-to-$B$-meson FF, the $\Hcc$ channel amounts to a negligible sub-permille effect. We therefore decide not to show it in Fig.~\ref{fig:b-had}. We further consider the semi-inclusive process as our baseline, and then investigate whether the in-jet process can enhance the sensitivity to the $y_b$ extraction.

Regarding the semi-inclusive process, shown in the top row of Fig.~\ref{fig:b-had}, the results obtained with the two sets are compatible within theoretical uncertainties for both the $\Hbb$ and $\Hgg$ channels.
The predictions for the $\Hbb$ channel are maximal for $\xh \in [0.3,0.5]$, where they reach more than 99\% of the total $B$-meson yield.
On the other hand, the $\Hgg$ contribution monotonically decreases from $\approx 3$\% at $\xh=0.15$ to 0.03\% at \mbox{$\xh=0.65$}.
Therefore, placing a cut on $\xh \gtrsim 0.3$ suppresses the \mbox{$\Hgg$} background below a percent effect, singling out the $\Hbb$ signal for the extraction of $y_b$.

In the bottom row of Fig.~\ref{fig:b-had} we show predictions at NNLO for the $B$-meson-in-jet production cross section differential in $x_j$.
Across the whole spectrum, the results obtained with the two FF sets carry sizeable scale variation uncertainties, which make them compatible with each other.
The central predictions differ particularly for the $\Hgg$ channel, where the $g\to B$ component of the FF sets dominates, suggesting a poorly constrained $D_g^B$ fragmentation function.

In the bulk of the distribution, the exclusive setup leads to a further suppression of the $\Hgg$ channel with respect to the $\Hbb$ one.
In particular, the $\Hgg$ contribution to the semi-inclusive production amounts to a 0.63\% effect on the total over the selected $\xh$ range, while it represents 0.15\% of the total $B$-meson-in-jet yield over the considered $x_j$ interval.
This provides a factor of 4 reduction of the $\Hgg$ background for the $y_b$ extraction.
On the other hand, the enhancement of contributions to the \mbox{$\Hbb$} channel comes at the price of a reduction in the number of events by a factor of 8.7.
Thus, fully exploiting the potential of FCC-ee will require a careful assessment of the trade-off between inclusive and exclusive observables.

\section{\texorpdfstring{$D$}{D}-Meson Results}
\label{sec:d-results}

In this section we replicate the study conducted on the $B$-meson production case to assess whether and how hadronic observables can improve the handle on the $c$-quark Yukawa coupling extraction.
As before, we consider both the semi-inclusive and the in-jet production of $D$-mesons.

\begin{figure}[ht!]
    \centering
    \includegraphics[width=\linewidth]{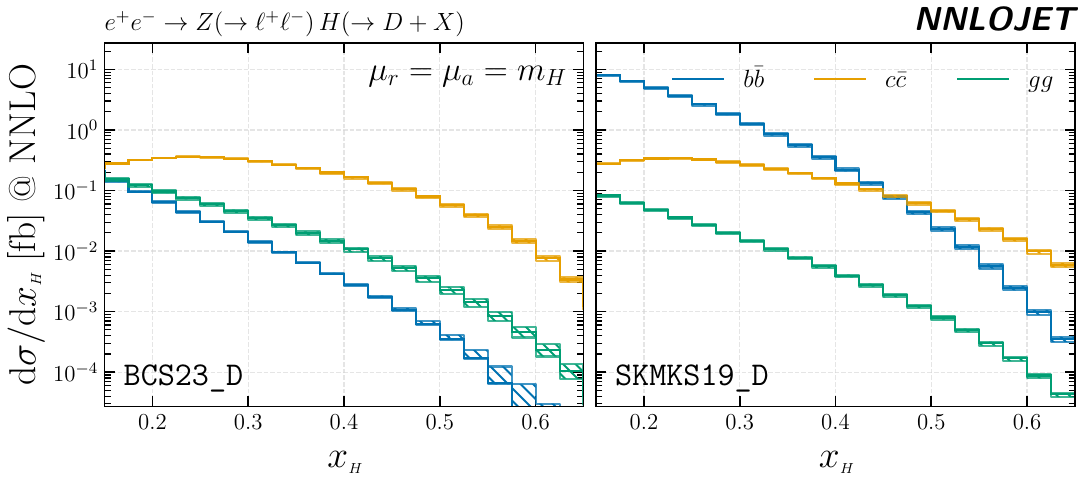}
    \includegraphics[width=\linewidth]{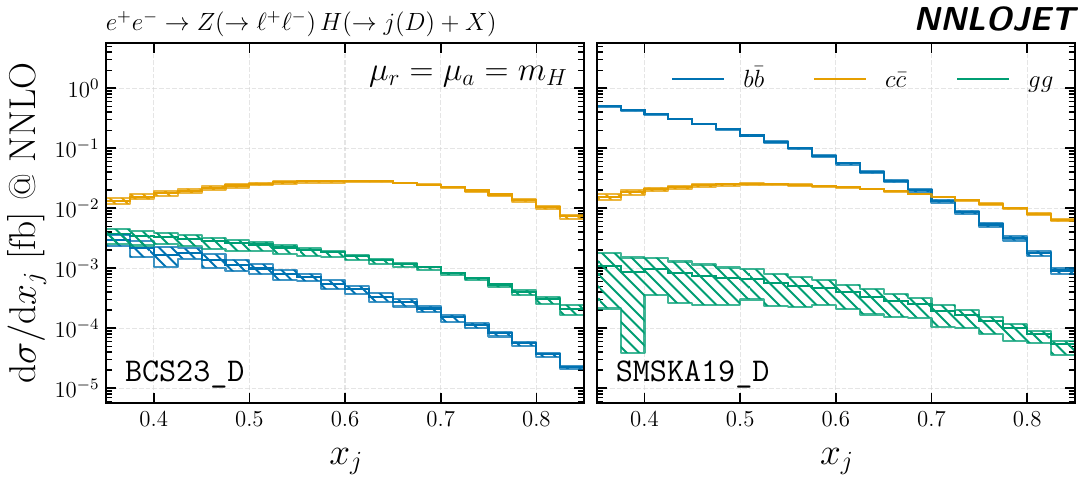}
    \caption{Predictions of the cross section distribution for semi-inclusive (top) and in-jet (bottom) $D$-meson production respectively differential in $\xh$ and $x_j$ for $\Hbb$ (blue), $\Hcc$ (yellow) and $\Hgg$ (green) channels at NNLO produced with the \CNOD (left) and the \SKMD (right) FF sets. Bands indicate the 7-point scale variation envelope.}
    \label{fig:d-mes}
\end{figure}
In the top row of Fig.~\ref{fig:d-mes} we display the NNLO predictions for the semi-inclusive $D$-meson cross section differential in the $\xh$ variable obtained with the \CNOD~\cite{Bonino:2023icn} (left) and \SKMD~\cite{Salajegheh:2019nea} (right) NNLO FF sets.
The $\Hcc$ channel, completely negligible in the case of \mbox{$B$-meson} production, now constitute the leading contribution over the entire $\xh$ spectrum for the \CNOD set, and match the qualitative shape of the results obtained with the \SKMD set.
However, the distributions produced with the two FF sets are highly incompatible for the other two decay modes.
We observe a large overestimation, of about two orders of magnitude, of the $\Hbb$ cross section for the predictions produced with the \SKMD set with respect to those obtained with the \CNOD set.
This effect derives from the assumption of a valence-like parametrisation of the $b(\bar b)$-to-$D$-meson FF of the \SKMD set~\cite{Salajegheh:2019nea}, which is not present in the \CNOD set.
For any given FF set, since the total number of produced $D$-mesons is fixed, an overestimation of a certain partonic channel has to be compensated by an opposite effect in other contributions.
Therefore, the different parametrisations of the bottom fragmentation to $D$-mesons also affect the $\Hgg$ channel, even if the discrepancies are milder, resulting in a depletion at large $\xh$.
This is one clear example of how hadronic Higgs decays can lead to a precise extraction of currently unconstrained heavy-hadron FFs.
We then decide to retain the predictions computed with the \CNOD set as our baseline for further discussions.

Another crucial result shown in the top-left panel of Fig.~\ref{fig:d-mes} regards the inversion of the hierarchy of the three decay channels with respect to the jet case~\cite{Caletti:2025pot} without hadron identification.
Since the $c(\bar c)\to D$-meson FF is the largest in absolute value among the FFs, the $\Hcc$ channel becomes dominant, overcoming the suppression from the charm Yukawa coupling.
For $\xh\gtrsim 0.3$, the $\Hbb$ and the $\Hgg$ channels are about one order of magnitude smaller than the $\Hcc$ one.

Moving to the exclusive setup, shown in the bottom row of Fig.~\ref{fig:d-mes}, we observe that the dramatic difference between the two FF sets produces a worse handle on the $D_g^D$ FF of the \SKMD set, as reflected in the large scale variation uncertainties of the $\Hgg$ curve.
As observed in the $B$-meson analysis for the $\Hbb$ channel, for $D$-meson in-jet production, the $\Hcc$ channel is enhanced compared to the $\Hbb$ and $\Hgg$ ones, which represent the background for the extraction of the $y_c$ coupling.

To further quantify the improved sensitivity to the $\Hcc$ channel, we compute the signal-to-background ratio 
\begin{equation}
    R = \frac{\sigma^D(\Hcc)}{\sigma^D(\Hbb)+\sigma^D(\Hgg)}\,,
\end{equation}
where $\sigma^D$ is the integrated cross section under the curves presented in the left column of Fig.~\ref{fig:d-mes}.
For the semi-inclusive $D$-meson production, we observe a signal-to-background ratio $R = 3.2$, while for the two-jet setup we compute a ratio $R=8.1$, with an enhancement of a factor of $2.5$.
However, as already underlined in Sec.~\ref{sec:b-results}, the consideration of exclusive observables comes at the cost of reducing the number of selected events by an order of magnitude.

\section{Conclusions}
\label{sec:conclusion}

We present the first NNLO QCD predictions for identified-hadron production in $e^+e^-\to ZH$ at \mbox{$\sqrt{s}=240$~GeV}, with the $Z$ boson decaying leptonically and the Higgs boson decaying hadronically into $b\bar b$, $c\bar c$ and $gg$.
We consider both semi-inclusive and in-jet production of $B$- and $D$-mesons.

For $B$-meson production the $\Hbb$ channel always dominates, and requiring the hadron inside the leading jet further suppresses the $\Hgg$ contribution to a sub-percent effect.
For $D$-mesons, we observe significant discrepancies between predictions produced with the selected FF sets, due to different parametrisation choices.
In the distributions obtained with the \CNOD set, the $\Hcc$ channel becomes the dominant one, and the in-jet setup further enhances it with respect to the other decay modes.

Identified hadron observables will provide an additional handle on the couplings of the Higgs boson to quarks and gluons, enabling a better selection of the relevant decay channels.
At the same time, the hadronic decays of the Higgs boson at lepton colliders will offer an extremely clean environment for the determination of precise heavy-hadron FFs, delivering complementary information to the current and future SIA extractions.

\section*{Acknowledgments}
We are grateful to Giovanni Stagnitto for many fruitful discussions, for reading the manuscript and providing us with the \CNOD and \CNOB FF sets.

The work of SC has been supported by the Italian Ministry of Universities and Research (MUR) under the FIS grant (CUP: D53C24005480001, FLAME).
The work of AG and FM is supported by the Swiss National Science Foundation (SNF) under contract 200021-231259 and by the Swiss National Supercomputing Centre (CSCS) under project ID ETH5f.

\newpage

\bibliography{bibliography.bib}

\end{document}